\documentclass[sigconf,screen]{acmart}

\copyrightyear{2027}
\acmYear{2027}
\setcopyright{cc}
\setcctype{by-nc-nd}
\acmConference[CHI EA '27]{Proceedings of the Extended Abstracts of the
2027 CHI Conference on Human Factors in Computing Systems}{May 10--14,
2027}{Pittsburgh, PA, USA}
\acmBooktitle{Proceedings of the Extended Abstracts of the 2027 CHI
Conference on Human Factors in Computing Systems (CHI EA '27), May 10--14,
2027, Pittsburgh, PA, USA}
\acmDOI{10.1145/3856832.3871912}
\acmISBN{979-8-4007-3073-3/2027/05}

\newcommand{\workshopWebsite}{%
  \href{https://ambiguity-as-interface.github.io}{%
    \begingroup\urlstyle{same}%
    \textcolor[HTML]{9E2430}{\textbf{\nolinkurl{https://ambiguity-as-interface.github.io}}}%
    \endgroup}}

\begin{document}
\title[Ambiguity as Interface]{Ambiguity as Interface: Deferring Commitment in Generative Authoring}
\author{Kyung Hoon Hyun}
\affiliation{%
  \department{Design AI Lab}
  \department{Human-Centered AI Design Institute}
  \institution{Hanyang University}
  \city{Seoul}
  \country{Republic of Korea}}
\email{hoonhello@gmail.com}

\author{Haeyoung Kim}
\affiliation{%
  \department{School of Design}
  \institution{Carnegie Mellon University}
  \city{Pittsburgh}
  \state{Pennsylvania}
  \country{United States}}
\email{haeyoun2@andrew.cmu.edu}

\author{Seung Won Lee}
\affiliation{%
  \department{Human-Centered AI Design Institute}
  \institution{Hanyang University}
  \city{Seoul}
  \country{Republic of Korea}}
\email{lswgood0901@gmail.com}

\author{Byungsoo Kim}
\affiliation{%
  \department{Department of Graphic Design and Industrial Design}
  \institution{North Carolina State University}
  \city{Raleigh}
  \state{North Carolina}
  \country{United States}}
\email{bkim18@ncsu.edu}

\author{Semin Jin}
\affiliation{%
  \department{Human-Centered AI Design Institute}
  \institution{Hanyang University}
  \city{Seoul}
  \country{Republic of Korea}}
\email{seminijin@gmail.com}

\author{Jiin Choi}
\affiliation{%
  \department{Design AI Lab}
  \department{Human-Centered AI Design Institute}
  \institution{Hanyang University}
  \city{Seoul}
  \country{Republic of Korea}}
\email{jiin4900@gmail.com}

\author{Yoon Jung Choi}
\affiliation{%
  \department{Industrial Design}
  \department{School of Design}
  \institution{Virginia Tech}
  \city{Blacksburg}
  \state{Virginia}
  \country{United States}}
\email{yjchoi@vt.edu}

\author{Kyungsik Han}
\affiliation{%
  \department{Department of Data Science}
  \institution{Hanyang University}
  \city{Seoul}
  \country{Republic of Korea}}
\email{kyungsikhan@hanyang.ac.kr}

\author{Sang Ho Yoon}
\affiliation{%
  \department{Graduate School of Culture Technology}
  \institution{KAIST}
  \city{Daejeon}
  \country{Republic of Korea}}
\email{sangho@kaist.ac.kr}

\author{Roger Blanco i Ribera}
\affiliation{%
  \department{Department of Interior Architecture Design}
  \institution{Hanyang University}
  \city{Seoul}
  \country{Republic of Korea}}
\email{roger.blancoribera@gmail.com}

\renewcommand{\shortauthors}{Hyun et al.}

\begin{abstract}
Creators discover what they want as they create. Generative AI can expand this exploration but also fills in details creators would rather leave open. How can interfaces let creators indicate what is provisional, what remains open, and what they are ready to commit to? We treat ambiguity as a feature of interaction that creators can express and adjust. Bringing together creative practitioners and researchers in design, HCI, machine learning, cognition, and creativity, we connect four questions: how to capture tentative interests and deferred decisions, how to represent and model them, how creators manage commitment and revise system interpretations, and how to evaluate support as intentions evolve. In two in-person sessions, participants across creative domains identify where current tools encourage premature commitment, then prototype interactions that let creators keep decisions open, tentative, and revisable. We aim to develop a design space and shared research agenda for ambiguity-aware generative authoring.
\end{abstract}


\maketitle
\setlength{\emergencystretch}{1.5em}

\begin{figure*}[t]
  \centering
  \includegraphics[width=0.73\textwidth]{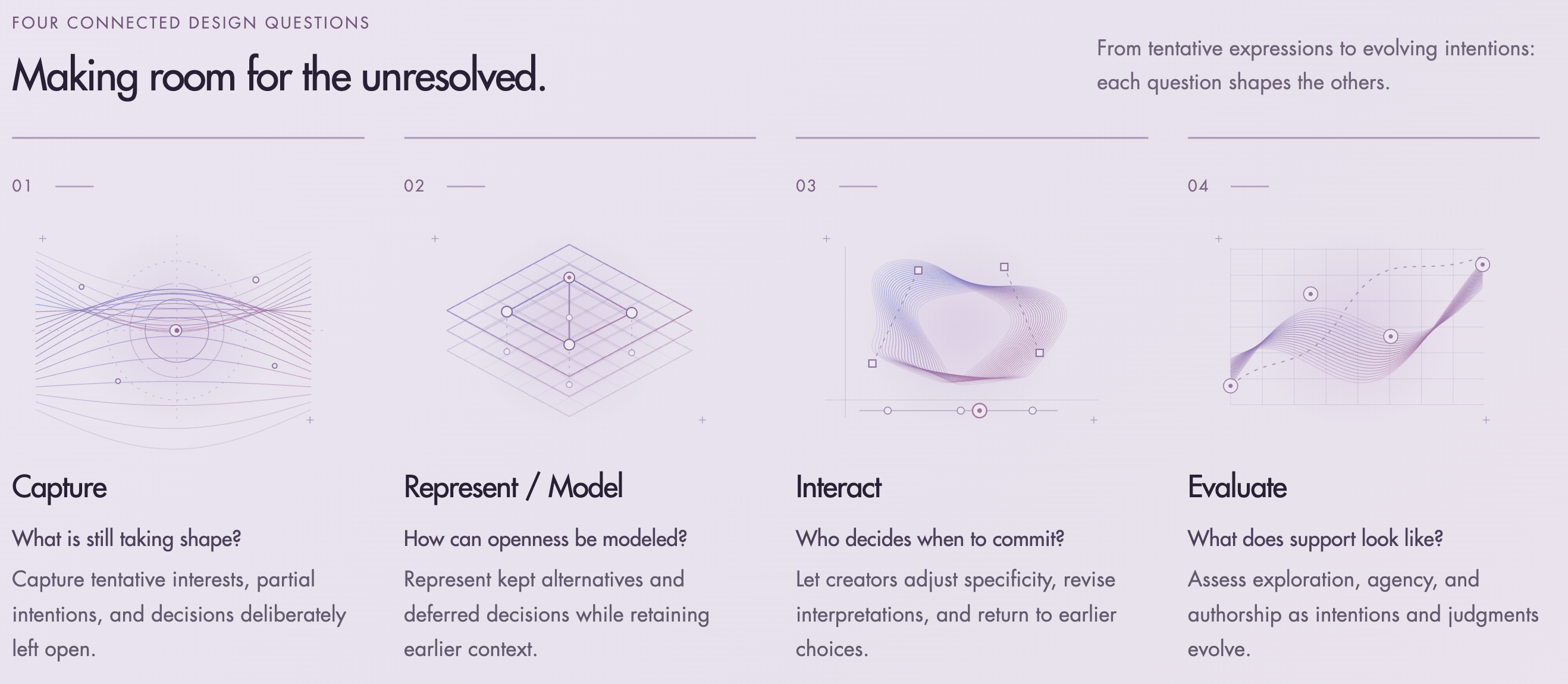}
  \caption{Four connected design questions for ambiguity-aware generative authoring: capturing tentative intent, representing open decisions, enabling creators to manage commitment, and evaluating support as intentions evolve.}
  \Description{Under the heading Making room for the unresolved, four panels outline connected questions for ambiguity-aware generative authoring. Capture asks what is still taking shape, including tentative interests, partial intentions, and decisions deliberately left open. Represent/Model asks how openness can be modeled while retaining earlier context, kept alternatives, and deferred decisions. Interact asks who decides when to commit and supports specifying, revising interpretations, and returning to earlier choices. Evaluate asks what support looks like as intentions and judgments evolve, including exploration, agency, and authorship.}
  \label{fig:framework}
\end{figure*}
\section{Motivation}
\label{sec:motivation}

In creative workflows, creators develop and refine their goals through exploration. They gather references, generate and compare alternatives, keep promising results while trying other directions, and return to earlier ideas. Throughout this process, problems and solutions develop together \cite{dorst2001creativity}. Representations that allow multiple interpretations can also provide resources for exploration \cite{gaver2003ambiguity}. Leaving decisions open is therefore a working state in which creators can develop a direction through further experience and judgment.

Generative AI can broaden this exploration by rapidly producing alternatives, yet keeping decisions open presents a challenge. Prompt-based interfaces ask creators to put their intentions into words, even when those intentions are difficult to express or still forming \cite{chung2023promptpaint,kreminski2024intent,wen2026adaptive}. When details remain unspecified, generation draws on learned model priors to produce concrete outputs. These outputs may appear complete even where the creator has not made a decision. They can also redirect attention toward evaluating and elaborating suggested ideas before creators have fully developed their own direction \cite{bhat2026reactive}. Unexpected results can offer productive surprise that opens new directions \cite{son2024genquery}, but they can also introduce misalignment or encourage design fixation and premature convergence \cite{kreminski2024intent,wadinambiarachchi2024effects}. Empirical findings reflect this range of possibilities: participants have reported discovering preferences during interaction \cite{wen2026adaptive} and feeling greater agency and ownership \cite{fu2026vistoria}, while other work has found reduced diversity across writers' stories \cite{doshi2024generative}. Taken together, these findings motivate examining when AI suggestions expand or narrow exploration across domains, creative stages, and interaction methods \cite{kim2026sketch}. How creators perceive these contributions also matters. Making interaction histories visible can help others understand how human and AI contributions developed \cite{siddiqui2026draftmarks}, yet making AI contributions explicit can also unsettle creators' sense of authorship \cite{hu2026plotania}. Creators' accounts of authorship also emphasize conceptual contributions such as research, framing, and design direction \cite{kim2026authorship}. This raises the question of whether distinguishing requested and model-introduced content changes creators' later judgments and sense of authorship.

Interactions beyond prompt writing offer ways to address this challenge. Creators can refine requirements and explore ideas through questions and answers \cite{wen2026adaptive,yuan2022wordcraft}, develop directions through visual comparison and selection \cite{son2024genquery}, adapt narrative strategies through manipulable representations \cite{zhang2026narrix}, and express desired changes through direct editing \cite{chung2023promptpaint,choi2025genpara}. However, the same action can convey different intentions. Selecting a draft may express an established preference, tentative interest in one feature, or a wish to explore further. Likewise, difficulty expressing an existing intention and discovering an intention through making may require different forms of support \cite{kreminski2024intent}. Preference elicitation and preference learning provide ways to turn comparisons and edits into computational models \cite{koyama2014crowd,koyama2016selph}, which can guide the generation of design suggestions \cite{koyama2022assistant}. Wen et al.\ describe a tension between eliciting pre-existing preferences and supporting exploratory discovery \cite{wen2026adaptive}. This leaves open how systems should distinguish uncertainty about an existing preference from the formation of a new one, and represent deferred decisions and changes in direction while retaining earlier context. Preserving relations among expressed ideas can help systems interpret subsequent input in context \cite{choi2026cogchat}. A shift may also reflect an analogy or personal association that similarity between artifacts alone does not reveal. Capturing these connections remains a modeling question for creativity support tools.

The central question is how to design interactions in which creators' expressions and systems' interpretations shape one another. Addressing these questions requires connecting different perspectives on ambiguity. Computational approaches to intent elicitation often seek to reduce uncertainty about what users want \cite{wen2026adaptive}, while design research also examines how openness to interpretation can support engagement and exploration \cite{gaver2003ambiguity}. These concerns intersect across four connected design questions (Figure~\ref{fig:framework}): how creators' judgments become observable signals (Capture), how models represent and interpret those signals (Represent/Model), how creators adjust what to specify and what to leave open (Interact), and how we assess whether this support benefits creative work (Evaluate). Choices in each area shape the others. Feedback interfaces affect judgment accuracy and cognitive effort \cite{shi2025dxhf}, while the way models guide exploration can affect sense of agency and expressiveness \cite{chan2022optimization}. Evaluation must also account for changes in direction and judgment criteria that short studies with fixed goals may not capture, as well as changes in self-efficacy and trust associated with how creators delegate work to AI over successive interactions \cite{park2026authorship}. It needs to distinguish agency over the process, authorship of the outcome, and credit attributed to AI. These connections call for shared ways of discussing which forms of ambiguity to maintain or resolve, how to capture and model evolving intent, and how to evaluate the resulting support.

The workshop brings creative practitioners and researchers together to prototype interactions that let creators leave decisions open and revisit earlier choices \cite{kim2026queryswitch}. Working through concrete creative situations will help groups test assumptions about user behavior against their own experience. Comparing prototypes and their design rationales across domains \cite{frich2019mapping} will inform a design space and shared research agenda for generative authoring.
\section{Organizers}
\label{sec:organizers}

The organizing team combines expertise in computational modeling of creative intent, generative design systems, embodied and multimodal interaction, and design practice and education. These perspectives link technical approaches to capturing and representing evolving intent with practical questions about creative agency, authorship, and the evaluation of AI-supported exploration.

\textbf{Kyung Hoon Hyun} is a tenured Professor of Interior Architecture Design and Director of the Human-Centered AI Design Institute at Hanyang University. He researches computational design, design automation, and human--computer interaction. He was selected as a 2026 member of the Young Korean Academy of Science and Technology (YKAST). He will oversee workshop planning and guide the research agenda.

\textbf{Haeyoung Kim} is an Assistant Professor at Carnegie Mellon University's School of Design. Her research explores tangible and embodied interaction, human-centered AI, and the evaluation of creativity and authorship. She will co-facilitate sessions and group discussions throughout the collaborative design activities.

\textbf{Seung Won Lee} is a Postdoctoral Researcher at the Human-Centered AI Design Institute, Hanyang University. He studies designers' implicit preferences and how generative AI interfaces shape creative processes. He has published at ACM CHI and in International Journal of Human-Computer Interaction and Advanced Engineering Informatics. He will co-facilitate sessions and group discussions throughout the collaborative design activities.

\textbf{Byungsoo Kim} is an Assistant Professor in the Department of Graphic Design and Industrial Design at North Carolina State University. He studies authorship and creative agency in human--AI design and develops embodied co-creation tools, including the paper-based co-doodling system TRACE. He will help document workshop outputs and synthesize them into a design space and research agenda.

\textbf{Semin Jin} is a Postdoctoral Researcher at the Human-Centered AI Design Institute, Hanyang University. She builds and evaluates generative AI systems for spatial design, studying human behavior, perception, and collaboration. Her work appears at ACM CHI and in Automation in Construction. She will co-facilitate sessions and group discussions throughout the collaborative design activities.

\textbf{Jiin Choi} is a Ph.D. candidate at the Design AI Lab, Human-Centered AI Design Institute, Hanyang University. Her research on cognitive space modeling and intent-aware visual interfaces examines evolving intentions and design ambiguity. Her work spans ACM CHI, ACM UIST, and Advanced Engineering Informatics. She will help document workshop outputs and synthesize them into a design space and research agenda.

\textbf{Yoon Jung Choi} is an Assistant Professor of Industrial Design at Virginia Tech's School of Design. Her research explores human--AI collaboration, design education, and responsible AI. She will help document workshop outputs and synthesize them into a design space and research agenda.

\textbf{Kyungsik Han} is an Associate Professor in the Department of Data Science at Hanyang University. His group studies human--AI interaction and large language models for decision-making and collaboration. He will prepare and test prototyping tools, starter templates, and model/API access in advance, and provide on-site technical support.

\textbf{Sang Ho Yoon} is an Associate Professor in the Graduate School of Culture Technology and an Adjunct Professor in the School of Computing at KAIST. He researches embodied human--AI interaction, multimodal sensing, and haptics, with applications in XR and Physical AI. He will prepare and test prototyping tools, starter templates, and model/API access in advance, and provide on-site technical support.

\textbf{Roger Blanco i Ribera} is an adjunct professor at Hanyang University and a graphics researcher. He has led VFX R\&D on productions such as Squid Game and Casino and develops tools for artists' creative exploration. He will prepare and test prototyping tools, starter templates, and model/API access in advance, and provide on-site technical support.
\section{Activities}
\label{sec:activities}

The workshop will comprise two 90-minute sessions, separated by a break, for 20--40 participants. The first session will identify challenges across creative domains; the second will explore responses through collaborative design and prototyping. Accepted position papers, activity instructions, and starter templates will be available on the workshop website (\workshopWebsite) at least one week beforehand.

\subsection{Session 1 (90 minutes)}

\noindent\textbf{Opening (5 min).} Organizers will introduce the workshop goals and four themes---Capture, Represent/Model, Interact, and Evaluate---and explain the activities and intended outcomes.

\noindent\textbf{Invited Talk (30 min).} We will invite a researcher in design, HCI, or human--AI creativity to give a 25-minute talk followed by five minutes of Q\&A. The talk will offer perspectives on supporting creative exploration and evolving intent, providing a starting point for group discussions.

\noindent\textbf{Position-Paper Introductions (25 min).} Representatives from approximately ten accepted position paper teams will each have around two minutes to introduce their creative domain, paper topic, and a question to explore. These conversational introductions will not require slides. Organizers will record emerging challenges on a digital shared board to inform topic formation and group discussions.

\noindent\textbf{Topic Formation (5 min).} Organizers will prepare candidate topics from accepted papers and refine them using the digital shared board, presenting four to six topics. All attendees, including those without a position paper, will choose a topic and join a group of up to six; multiple groups may work on the same topic. Organizers will encourage disciplinary diversity within groups, which will continue through both sessions.

\noindent\textbf{Group Work: Identifying Challenges (25 min).} Groups will use the full 25 minutes to discuss and document one challenge from the papers or their practice, distinguishing intentions that are difficult to articulate from decisions deliberately left open. Using a short template on the digital shared board, each group will record a creative scenario, a limitation of existing tools, and an opportunity for interaction design in individual or collaborative authoring. Organizers will circulate to support discussion and identify connections; these records will inform Session 2.

\subsection{Session 2 (90 minutes)}

\noindent\textbf{Group Work: Ideation and Prototyping (50 min).} Topic groups will continue into ideation, each building on one challenge identified in Session 1. Teams will design new forms of interaction---using sketching, spatial arrangement, sound, or multimodal combinations---that let creators express partial intentions, keep multiple possibilities open, and change direction without fully articulating a desired outcome. After 15 minutes of ideation, teams will spend 35 minutes storyboarding or acting out one interaction. The storyboard or enactment is the group's deliverable for the following sharing session. It should show what the creator leaves open and how the system responds. Teams with time to spare may implement the interaction using AI-assisted coding. Organizers will provide starter templates, model/API credits, and technical support. 

\noindent\textbf{Sharing, Reflection, and Synthesis (40 min).} Each team will have up to two minutes to present its concept, research question, and evaluation approach. Organizers will cluster ideas and challenges on the digital shared board. Participants will compare how interactions preserve ambiguity, support evolving intent, or introduce constraints across domains and individual or collaborative settings. Together, they will map design opportunities and prioritize research questions across the four themes, then identify directions for follow-up collaboration. Organizers will subsequently consolidate these outputs into a design space and shared research agenda.
\section{Accessibility}

No specialized accessibility arrangements are currently anticipated. Before the workshop, we will contact participants to identify accessibility needs and arrange appropriate accommodations. We will encourage submissions in accessible formats. During the workshop, we will use platforms supporting live captions for presentations and whole-group discussions, while allowing participants to contribute to design activities through sketches, slides, or optional coding. Anyone unable to attend in person, including when seats are full, can use the activity materials on the website and comment on the draft research agenda there.
\section{After the Workshop}

We will maintain a dedicated Slack workspace to share resources, continue discussions, and coordinate collaborations across Design, HCI, and AI/ML. Participants will be encouraged to refine their group outputs and identify open research questions. After the workshop, the organizers will publish the resulting design space and research agenda on the workshop website. They will keep the agenda open for public comment and use the feedback to refine it over time.
\section{Plans to Publish Workshop Proceedings}

With authors' consent, accepted position papers will be made available on the workshop website, following the dissemination plans of the CHI 2026 workshops Herding CATs \cite{kreminski2026herding} and Tools for Thought \cite{zhang2026tools}. We will encourage authors to deposit their papers on arXiv using a shared workshop report number scheme. We also plan to deposit a synthesis of the workshop contributions and outcomes on arXiv. All arXiv submissions are subject to its acceptance policies.
\section{Call for Participation}

How can generative AI support creative intent as it evolves? We invite researchers and practitioners in design, HCI, machine learning, cognition, and creativity to explore how ambiguity can become a productive resource in human--AI creative interaction.

The workshop will consist of two consecutive, in-person sessions combining experience sharing, interdisciplinary discussion, and collaborative prototyping. Groups will storyboard or enact one interaction and compare how their designs support evolving intent. Groups may also code their interaction if time permits. Our goal is to develop a shared design space, identify open research questions, and articulate a shared research agenda for future creativity support tools. Participants should bring a laptop for the hands-on collaborative design activities; programming experience is not required. Organizers will provide starter templates, basic prototyping tools, model/API credits, and technical support to help participants explore interaction concepts through their preferred methods and materials.

For priority consideration, submit a 2--4 page position paper in the ACM single-column format describing relevant research, a creative experience, design examples, or an open question related to ambiguity and generative AI. Submissions should be made through the submission link provided on the workshop website: \workshopWebsite.

We expect approximately 20--40 participants. Authors of accepted position papers have priority. Other CHI attendees can join a topic group on site as space permits. With authors' consent, accepted papers will be published on the workshop website, and we plan to release a public synthesis report following the workshop. At least four organizers will register for and attend the workshop in person.

\begin{acks}
This work was supported by the Industrial Technology Innovation Program (RS-2025-02317326, Development of AI-Driven Design Generation Technology Based on Designer Intent), funded by the Ministry of Trade, Industry \& Energy (MOTIE, Korea), and by a National Research Foundation of Korea (NRF) grant funded by the Korean government (MSIT, RS-2026-25486709).
\end{acks}

\bibliographystyle{ACM-Reference-Format}
\bibliography{references}
\end{document}